\documentclass[aps,physrev,reprint,hidelinks,groupedaddress,floatfix,]{revtex4-2}
\usepackage[etbb]{newtx}
\usepackage{orcidlink}
\usepackage{siunitx}
\DeclareSIUnit{\angstrom}{\text{\AA}}
\DeclareSIPrefix\micro{\text{\textmu}}{-6}
\usepackage{chemformula}
\usepackage{physics}
\usepackage{amsmath}

\usepackage{hyperref}
\begin{document}

% Use the \preprint command to place your local institutional report
% number in the upper righthand corner of the title page in preprint mode.
% Multiple \preprint commands are allowed.
% Use the 'preprintnumbers' class option to override journal defaults
% to display numbers if necessary
%\preprint{}

\title{Thermal collapse and dynamical narrowing of a Th-229 nuclear clock transition in Calcium Fluoride}

% repeat the \author .. \affiliation  etc. as needed
% \email, \thanks, \homepage, \altaffiliation all apply to the current
% author. Explanatory text should go in the []'s, actual e-mail
% address or url should go in the {}'s for \email and \homepage.
% Please use the appropriate macro foreach each type of information

% \affiliation command applies to all authors since the last
% \affiliation command. The \affiliation command should follow the
% other information
% \affiliation can be followed by \email, \homepage, \thanks as well.
\author{Martin Pimon\orcidlink{https://orcid.org/0000-0001-7784-463X}}
\email{martin.pimon@tuwien.ac.at}
% \affiliation{Institute for Theoretical Physics, TU Wien, Wiedner Hauptstrasse 8-10/E136, 1040 Vienna, Austria}
\affiliation{Vienna Center for Quantum Science and Technology, Atominstitut, TU Wien, Vienna, Austria}
% \altaffiliation{Wolfgang Pauli Institute, Oskar-Morgenstern-Platz 1, 1090 Vienna, Austria}
% \affiliation{Institute for Theoretical Physics, TU Wien, Wiedner Hauptstrasse 8-10/E136, 1040 Vienna, Austria}
\author{Ira Morawetz\orcidlink{https://orcid.org/0009-0001-4071-7749}}
\affiliation{Vienna Center for Quantum Science and Technology, Atominstitut, TU Wien, Vienna, Austria}
\author{Felix Schneider\orcidlink{https://orcid.org/0009-0003-6522-5788}}
\affiliation{Vienna Center for Quantum Science and Technology, Atominstitut, TU Wien, Vienna, Austria}
\author{Luca Toscani De Col\orcidlink{0009-0001-1907-0688}}
\affiliation{Vienna Center for Quantum Science and Technology, Atominstitut, TU Wien, Vienna, Austria}
\author{Niklas Sempelmann\orcidlink{0009-0005-7822-9627}}
\affiliation{Vienna Center for Quantum Science and Technology, Atominstitut, TU Wien, Vienna, Austria}
\author{Anna-Sophie Berger\orcidlink{0009-0008-6008-4062}}
\affiliation{Vienna Center for Quantum Science and Technology, Atominstitut, TU Wien, Vienna, Austria}
\author{Michael Bartokos\orcidlink{0009-0004-7610-9122}}
\affiliation{Vienna Center for Quantum Science and Technology, Atominstitut, TU Wien, Vienna, Austria}
\author{Oliver Hale}
\affiliation{Vienna Center for Quantum Science and Technology, Atominstitut, TU Wien, Vienna, Austria}
\author{Sebastian Lahs\orcidlink{0009-0003-1041-5920}}
\affiliation{Vienna Center for Quantum Science and Technology, Atominstitut, TU Wien, Vienna, Austria}
\author{Fabian Schaden\orcidlink{0000-0001-7154-0440}}
\affiliation{Vienna Center for Quantum Science and Technology, Atominstitut, TU Wien, Vienna, Austria}
\author{Kjeld Beeks\orcidlink{https://orcid.org/0000-0002-8707-6723}}
\affiliation{Vienna Center for Quantum Science and Technology, Atominstitut, TU Wien, Vienna, Austria}

\author{Andreas Grüneis\orcidlink{https://orcid.org/0000-0002-4984-7785}}
\affiliation{Vienna Center for Quantum Science and Technology, Atominstitut, TU Wien, Vienna, Austria}
\author{Thorsten Schumm\orcidlink{https://orcid.org/0000-0002-1066-202X}}
\email{thorsten.schumm@tuwien.ac.at}
\affiliation{Vienna Center for Quantum Science and Technology, Atominstitut, TU Wien, Vienna, Austria}
% \affiliation{Institute for Atomic and Subatomic Physics, TU Wien, Stadionallee 2, 1020 Vienna, Austria}

\author{Xu-Fei Yin\orcidlink{https://orcid.org/0009-0009-5309-9351}}
\affiliation{ University of Science and Technology of China, Hefei, Anhui 230026, China}
\author{Pengfei Wang\orcidlink{https://orcid.org/0000-0002-2660-2427}}
\affiliation{ University of Science and Technology of China, Hefei, Anhui 230026, China}
\author{Jinming Liu} 
\affiliation{ University of Science and Technology of China, Hefei, Anhui 230026, China}
\author{Hanlin Wang}
\affiliation{ University of Science and Technology of China, Hefei, Anhui 230026, China}
\author{Zhouzhi Tan}
\affiliation{ University of Science and Technology of China, Hefei, Anhui 230026, China}
\author{Xuan Fan}
\affiliation{ University of Science and Technology of China, Hefei, Anhui 230026, China}
\author{Zixuan Li}
\affiliation{ University of Science and Technology of China, Hefei, Anhui 230026, China}
\author{Chengrun Leng}
\affiliation{ University of Science and Technology of China, Hefei, Anhui 230026, China}
\author{Mingxuan Zhang}
\affiliation{ University of Science and Technology of China, Hefei, Anhui 230026, China}
\author{Han-Ning Dai}
\affiliation{ University of Science and Technology of China, Hefei, Anhui 230026, China}
\author{Zhiqiang Zhang}
\affiliation{ University of Science and Technology of China, Hefei, Anhui 230026, China}
\author{Jian-Wei Pan}
\affiliation{ University of Science and Technology of China, Hefei, Anhui 230026, China}
\author{Yu-Ao Chen}
\affiliation{ University of Science and Technology of China, Hefei, Anhui 230026, China}

%Collaboration name if desired (requires use of superscriptaddress
%option in \documentclass). \noaffiliation is required (may also be
%used with the \author command).
%\collaboration can be followed by \email, \homepage, \thanks as well.
%\collaboration{}
%\noaffiliation

\date{\today}

\begin{abstract}
% insert abstract here
Laser spectroscopy of the thorium-229 nuclear transition in calcium fluoride crystals revealed two dominant defect sites, termed O- and D-center, with vastly different characteristics. While the D-center linewidths are consistent with strain-induced inhomogeneous broadening, the microscopic configuration and broadening mechanism of the dominant O-center remained elusive. Here we show that it consists of a single thorium substituting for calcium, fully charge compensated by two additional fluorides, in a $C_{3v}$ point group symmetric arrangement. Laser spectroscopy performed at elevated temperatures shows that thermal motion of fluorines in the cubic environment averages the electric field gradient to zero and narrows the nuclear quadrupole structure to a single spectroscopic line. We illustrate the dynamical narrowing by operating a nuclear clock on the O-center at up to \SI{473}{\kelvin} (\SI{200}{\degreeCelsius}) crystal temperature. With decreasing temperature, the line broadens until it becomes too broad to detect. Below about \SI{110}{\kelvin}, the defect configuration freezes and the characteristic quadrupole spectrum emerges, determined by a static electric field gradient with $V_{zz} = \SI{-77.2(5)}{\volt\per\square\angstrom}$ and an asymmetry $\eta = \num{0.027(10)}$, consistent with the axial symmetry of the $C_{3v}$ center. A single rate law describes both the broadening and the narrowing, with an activation energy of \SI{132 \pm 8}{\milli\electronvolt} (statistical) $\pm\,\SI{10}{\milli\electronvolt}$ (systematic), in agreement with density functional theory simulations. This work establishes thorium-229 nuclear laser spectroscopy for studies of dynamical properties of solid-state defect systems.
\end{abstract}

% insert suggested keywords - APS authors don't need to do this
%\keywords{}

%\maketitle must follow title, authors, abstract, and keywords
\maketitle

% body of paper here - Use proper section commands
% References should be done using the \cite, \ref, and \label commands
\section{Introduction}
The concept of doping mesoscopic amounts of thorium-229 into solid-state hosts to increase signal yield in nuclear laser spectroscopy~\cite{Peik2003Nuclear, Kazakov2012Performance} prompted the question of the microscopic defect structure around the thorium atom. \textcite{Dessovic2014Thorium}, in the first numerical investigation on thorium-doped calcium fluoride (\ch{Th:CaF_2}), assumed substitutional replacement of calcium for thorium due to their mutually cationic character. However, the oxidation state difference of thorium ($4+$) and calcium ($2+$) favors the absorbance of two unbound electrons by the environment. \textcite{Dessovic2014Thorium} then considered various local charge compensation models and concluded two interstitial $\ch{F^-}$ anions as the main compensation mechanism. This picture was further substantiated by the observation that the transparency of \ch{Th:CaF_2} could be improved by annealing the crystals in an atmosphere saturated with fluorine~\cite{Beeks2023Growth, Beeks2024Optical}. Subsequent Extended X-Ray Absorption Fine-Structure Spectroscopy (EXAFS) experiments showed best agreement for structural models with a coordination number on thorium of 10 and a point group symmetry of $C_{3v}$ around the defect~\cite{Takatori2025Characterization}, further confirming the two extra fluorine hypothesis. The electric field gradient (EFG) of this arrangement in simulations is $V_{zz} \sim -\SI{70}{\volt \per \square \angstrom}$ with the point group symmetry restricting $\eta = 0$.

% D-center measurements.
In recent years, narrowband VUV laser spectroscopy enabled resolving the quadrupole structure of the low-lying thorium nuclear transitions at $\sim \SI{148}{\nano \meter}$. \textcite{Zhang2024Frequency}, utilizing a frequency comb, were the first to observe a set of transitions with an electric field gradient of $V_{zz} = \SI{106}{\volt \per \square \angstrom}$ and $\eta = 0.6$ in \ch{Th:CaF_2} (the ``D-center''), inconsistent with theoretical predictions at the time. The transitions remained reproducible across different measurements and crystals; while line centers vary with temperature but not with doping concentration~\cite{Higgins2025Temperature, Hiraki2026}, the linewidth correlates with doping concentration but shows no temperature dependence~\cite{Ooi2026Frequency}. Motivated by the latter finding, \textcite{Li2026Origin} identified a common origin for the observed linewidths in three different crystals, indicating strain-induced inhomogeneous broadening to dominate the line shape.

% O-center and new assignments
\textcite{Hiraki2026}, using a broader pulsed laser source,  independently observed the D-center transitions but also found another dominant signal (the ``O-center''). Combined, the O-center and D-center made up more than $\SI{95}{\percent}$ of all defects across three crystals, with the relative amount $O/D$ depending on the doping concentration. The O-center only showed one large peak, situated roughly at the unsplit frequency of the D-center. This signature appeared to be an unresolved quadrupolar spectrum, implying a vanishing electric field gradient. Only the cubic $O_h$ symmetry of the \ch{CaF_2} host can cause the EFG to vanish, hence \textcite{Hiraki2026} attributed the O-center to an isolated, charged, substitutional thorium with nonlocal charge compensation, thereby introducing some friction to the EXAFS findings. The $D$-center was attributed to a charged bare thorium dimer on nearest neighbor positions, with simulations showing a match to the experimental EFG.

% O-center linewidth puzzle
\textcite{Morawetz2026} then characterized the line of the O-center with a narrowband continuous-wave laser and constrained $ V_{zz} = \SI{0.02 \pm 0.04}{\volt \per \square \angstrom}$. Furthermore, its linewidth was found to be exceptionally large at $\sim \SI{1}{\mega \hertz}$; if strain-induced broadening was to dominate the broadening mechanism, the O-center strain-sensitivity would have to be around ten times stronger than that of the D-center, even though the structural properties of the proposed defect models did not imply any such distinctions.

In this work, we resolve the tension between the EXAFS-favored $C_{3v}$ structure and the unsplit O-center line. We argue that thermally activated fluorine hops reorient the defect geometry axis, over which the EFG averages to zero. Such averaging by random motion, known as motional narrowing, is a classic effect in magnetic resonance and Mössbauer spectroscopy~\cite{Anderson1954A,Kubo1954,Blume1968Stochastic,Tjon1968Moessbauer,Abragam1983The, Lindley1966Study, Leider1968Mossbauer}, in which a fluctuating interaction of strength $\Delta$ is averaged when its correlation time $\tau_c$ becomes short compared with $1/\Delta$. Defects that reorient among equivalent orientations are well known in other crystals~\cite{Narayanamurti1970Tunneling,Stavola1988Hydrogen}, and fluorine in \ch{CaF2} is mobile~\cite{Veigele1963Diffusion, Twidell1970Radiation, Schoonman1975Ionic}. Here we show that this mechanism acts on the \ch{^{229}Th} nucleus. The same mechanism was proposed independently in a theoretical study posted on 7 December 2026, while this work was being completed~\cite{Wang2026Identification}. Near room temperature, the quadrupole spectrum collapses into a single line whose width is set by the hop rate. On heating from \SIrange{288}{473}{\kelvin}, the O-center line narrows by a factor of about 4.5, while D-center lines b and c in the same crystal show no resolved width change over their measured temperature ranges. On cooling, the line broadens beyond recognition, and at still lower temperatures the $C_{3v}$ configuration freezes and the quadrupole-split lines reappear.

% The results
Experimental observations of the spectrum across various temperature points demonstrate both the expected narrowing of the unsplit line at higher temperatures and the frozen $C_{3v}$-induced quadrupole structure. By tracing the linewidth against temperature, we can compute the hopping rate and constrain the activation barrier. Our conclusions are supported by density functional theory simulations, which demonstrate the microscopic process employing transition state theory and long-running molecular dynamics simulations. In clock operation, a lock to the unsplit line at \SI{473}{\kelvin} (\SI{200}{\degreeCelsius}) is about eleven times more stable than at \SI{301}{\kelvin} (\SI{28}{\degreeCelsius}).

\section{Theory}
\label{sec:theory}

\subsection{Quadrupolar Coupling}

The electric field gradient (EFG) at the nucleus is the tensor of second derivatives of the electrostatic potential $\Phi(\vb{x})$ produced by all charges other than the nucleus itself,
\begin{equation}
    V_{ij} = \eval{\pdv{\Phi}{x_i}{x_j}}_{\vb{x}=0},
    \label{eq:efg}
\end{equation}
with the nucleus at the origin. As a symmetric, traceless rank-2 tensor, it can be fully characterized by two numbers in its principal axis system (PAS), conventionally $V_{zz}$, the eigenvalue of largest magnitude, $\abs{V_{zz}} \geq \abs{V_{yy}} \geq \abs{V_{xx}}$, and the dimensionless asymmetry parameter $\eta = (V_{xx} - V_{yy})/V_{zz}$, with $0 \leq \eta \leq 1$. The site symmetry of the nucleus can constrain these further: at a site of cubic symmetry the EFG vanishes, and at a site with a single $n$-fold rotation axis ($n \geq 3$), $\eta = 0$.

In the presence of an EFG, the degenerate sublevels of a nucleus with spin $I \geq 1$ and quadrupole moment $Q$ split under the Hamiltonian
\begin{equation}
    H_Q = \frac{e Q V_{zz}}{4I(2I -1)} \left[ 3 I_z^2 - \vb{I}^2
          + \eta \left( I_x^2 - I_y^2 \right) \right],
    \label{eq:HQ_PAS}
\end{equation}
expressed in the PAS of the EFG. For half-integer $I$, the levels remain doubly degenerate. In \ch{^{229}Th}, both the ground state ($I = 5/2$) and the isomer ($I = 3/2$) carry a quadrupole moment and split into three and two doublets, respectively. In an arbitrary Cartesian frame, $H_Q$ is linear in $V_{ij}$ and reads
\begin{equation}
    H_Q = \sum_{ij} \frac{eQV_{ij}}{6I(2I-1)}
          \left[ \frac{3}{2} \left( I_i I_j + I_j I_i \right)
          - \delta_{ij} \vb{I}^2 \right].
\end{equation}

In a solid, the EFG arises from the potential of the surrounding electrons and nuclei. These charges are not fixed, so the EFG fluctuates about its time average, $V(t) = \ev{V} + \delta V(t)$, and the instantaneous EFG can differ substantially from $\ev{V}$. Whether these fluctuations are resolved in the spectrum depends on how fast they are compared with the changes $\delta\omega$ of the transition frequencies that they cause. Two lines separated by $\Delta\omega$ can be distinguished only once their relative phase $\Delta\omega\, t$ has grown to about one radian, i.e., after $t \sim 1/\Delta\omega$; for typical $\Delta\omega \sim 2\pi \times \SI{100}{\mega\hertz}$ this is about \SIrange{1}{2}{\nano\second}. If the EFG changes on a time scale $\tau_c \ll 1/\Delta\omega$, the nucleus cannot follow the instantaneous splitting and evolves under the time-averaged Hamiltonian. Because $H_Q$ is linear in $V$, this is $\ev{H_Q(V)} = H_Q(\ev{V})$: the EFG tensor is averaged first, and the resulting Hamiltonian is then diagonalized.  In the opposite limit, $\tau_c \gg 1/\Delta\omega$, the nucleus resolves the splitting before the EFG changes. Each nucleus then shows the sublevel structure of its current configuration, and the spectrum consists of the lines of the individual static configurations. Different motions can fall into different regimes: lattice vibrations, with periods of \SIrange{0.1}{1}{\pico\second}, are always fast, and the EFG averages to its vibrationally averaged value, which differs from the EFG of the equilibrium geometry only by small thermal corrections. The reorientation of a defect, in contrast, can be fast or slow, depending on temperature and activation barriers.

\subsection{Defect Reorientation}

\begin{figure}[htb]
    \centering
    \includegraphics[width=0.66\linewidth]{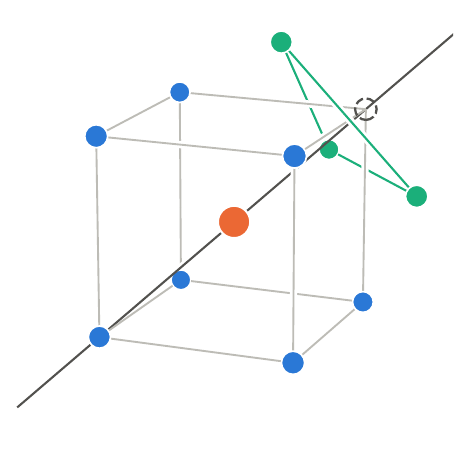}
    \caption{Sketch of the locally charge-compensated $C_{3v}$ configuration. The \ch{Th^4+} ion (orange) sits at the center of a cube of \ch{F-} ions (blue), one corner of which is vacant (dashed circle). Three fluorines (green) arrange in a $C_{3v}$ symmetric formation around this corner, giving thorium ten fluorine neighbors. The $C_3$ axis (black) runs through the thorium and the vacant corner along $\langle 111 \rangle$.}
    \label{fig:struct}
\end{figure}

In \ch{Th:CaF_2}, a \ch{Th^4+} ion substituting for \ch{Ca^2+} can be charge-compensated locally by two additional \ch{F-} ions. DFT calculations find the lowest-energy configuration of this complex to have $C_{3v}$ point symmetry, with the $C_3$ axis along a body diagonal $\langle 111 \rangle$ of the cubic host~\cite{Takatori2025Characterization}. In a simplified picture, seven of the eight lattice fluorides spanning a cubic cage around the thorium defect remain in their positions, while one displaces and, together with the two additional fluorides, situates around the vacancy respecting the $C_{3v}$ structure as we show in \autoref{fig:struct}.

A reorientation of this axis along any other body diagonal can proceed with only modest displacement of fluoride atoms. Thermal fluctuations push the configuration into a state where an adjacent cubic corner also becomes vacant and two of the three fluorides move towards it. If the configuration crosses the required barrier, the two fluorides reposition around the newly created vacancy, while the previous vacancy becomes occupied again.

The hops are thermally activated and are described by transition state theory (TST). The initial and final configurations are minima of the potential energy surface, connected by a minimum energy path (MEP). The highest point on the MEP is the transition state, where the energy is a maximum along the MEP and a minimum in every direction perpendicular to it. It therefore has exactly one imaginary vibrational mode, whose eigenvector points along the MEP. The activation energy $E_a$ is the energy of the transition state relative to the minimum. In harmonic TST~\cite{vineyard1957}, the rate of hops from the minimum through one transition state is
\begin{equation}
  k = \nu^{*}\, e^{-E_a / k_B T},
  \label{eq:htst}
\end{equation}
with the temperature-independent prefactor
\begin{equation}
  \nu^{*} = \frac{\prod_{i=1}^{3N-3} \nu_i}{\prod_{i=1}^{3N-4} \nu_i^{\ddagger}} .
  \label{eq:vineyard}
\end{equation}
Here $\nu_i$ are the normal-mode frequencies at the minimum, $\nu_i^{\ddagger}$ the real normal-mode frequencies at the transition state, and $N$ the number of atoms in the periodic supercell. The three uniform translations (zero frequency) are excluded from both products, and the imaginary mode from the product at the transition state. \autoref{eq:htst} assumes classical, harmonic vibrations, and that every trajectory crossing the transition state completes the hop (no recrossing). Note that $k$ is the rate per path; with three equivalent edge hops from each configuration, the total escape rate is $3k$.

The symmetry of the reorientation path follows from that of its end points. Consider an edge hop, in which the vacant corner moves along one cube edge. Since the energy is invariant under $O_h$, every operation of $O_h$ maps an MEP onto an MEP. The mirror $\sigma'$ maps every point of the MEP onto itself, so the whole path retains at least $C_s$ symmetry. The operations $\sigma$ and $C_2$ reverse the path: they map the configuration at fraction $t$ of its length onto the configuration at $1-t$. Only the midpoint, $t = 1/2$, is mapped onto itself, and it has $C_{2v}$ symmetry (\autoref{fig:path}). Our DFT simulations in \autoref{sec:results} will demonstrate that the $C_{2v}$ structure is the transition state and the configuration can hop between the orientations of the $C_3$ axis.

In the fast regime ($\tau_c \ll 1/\Delta\omega$), the nucleus then experiences the average of the four EFG tensors, and the cubic symmetry of the host makes this average vanish. We use cubic axes $x_1, x_2, x_3$ along the cube edges and keep $V_{zz}$ for the principal value. For a defect with its $C_3$ axis along $[111]$, the rotation $R(C_3)$ permutes the cubic axes cyclically, $x_1 \to x_2 \to x_3 \to x_1$. Invariance of the EFG, $V = R V R^\mathsf{T}$, then requires $V_{11} = V_{22} = V_{33}$ and $V_{12} = V_{23} = V_{31} \equiv v$ by symmetry of \autoref{eq:efg}. Since $\Tr V = 0$, the diagonal elements vanish, and
\begin{equation}
    V = v \begin{pmatrix} 0 & 1 & 1 \\ 1 & 0 & 1 \\ 1 & 1 & 0 \end{pmatrix}.
\end{equation}
Its eigenvalue along $[111]$ is $2v$, and the two perpendicular eigenvalues, e.g., along $[1\bar{1}0]$ and $[11\bar{2}]$, are $-v$, so the tensor is axial with $V_{zz} = 2v$. The other orientations follow by reflecting cubic axes, $x_i \to s_i x_i$, with $s_i \in \{ -1, 1 \}$, under which $V_{ij} \to s_i s_j V_{ij}$. These reflections belong to $O_h$, so all orientations are equivalent and share the same $V_{zz}$. Since $V_{ii} = 0$ and $s_i^2 = 1$, the EFG of a defect with its $C_3$ axis along $\vb{s} = (s_1, s_2, s_3)$ is
\begin{equation}
    V_{ij} = \frac{V_{zz}}{2} \left( s_i s_j - \delta_{ij} \right).
    \label{eq:axial_efg}
\end{equation}
$V_{ij}$ depends on $\vb{s}$ only through the products $s_i s_j$, so the orientations $\vb{s}$ and $-\vb{s}$ give the same tensor, and the eight possible positions of the vacant corner yield four distinct EFG tensors, one per body diagonal. Taking one representative per body diagonal,
$\vb{s}^{(1)} = (1,1,1),\quad \vb{s}^{(2)} = (1,-1,-1),\quad \vb{s}^{(3)} = (-1,1,-1),\quad \vb{s}^{(4)} = (-1,-1,1)$,
one finds $\sum_{n=1}^{4} s^{(n)}_i \, s^{(n)}_j = 4\,\delta_{ij}$. If the four axes are equally populated, the time-averaged EFG is
\begin{equation}
\ev{V_{ij}} = \frac{1}{4} \sum_{n=1}^{4} \frac{V_{zz}}{2} \left( s^{(n)}_i s^{(n)}_j - \delta_{ij} \right) = \frac{V_{zz}}{2} \left( \delta_{ij} - \delta_{ij} \right) = 0,
\label{eq:zerosum}
\end{equation}
and in the fast regime $H_Q(\ev{V}) = 0$: the five lines collapse into a single unsplit line.

Which regime applies is set by the hopping rate. The spectrum collapses only if the defect reorients many times among the four $\langle 111 \rangle$ axes within the time needed to resolve the quadrupole splitting, so that every nucleus samples all four EFG tensors almost equally often. However, the relevant time is not the residence time in one orientation but the time over which the defect becomes equally likely to be found in any of the four orientations $\vb{s}$, including its initial one. Let $P_1(\tau)$ be the probability of finding the defect oriented towards $\vb{s}^{(1)}$ at time $\tau$, given that it started there. It decreases by hops out of $\vb{s}^{(1)}$ at a total rate $3k$, and increases by hops back from the other three orientations, which together are occupied with probability $1 - P_1$:
\begin{equation}
  \dv{P_1}{\tau} = -3k \, P_1 + k\, (1 - P_1) = k - 4k\, P_1 .
\end{equation}
With $P_1(0) = 1$, the solution is
\begin{equation}
  P_1(\tau) = \frac{1}{4} + \frac{3}{4}e^{-4k\,\tau} .
\end{equation}
By symmetry, each of the other three orientations is occupied with probability $(1 - P_1)/3$. Since the four EFG tensors sum to zero, the mean EFG of a defect that started in $\vb{s}^{(1)}$ is
\begin{equation}
  \ev{V(\tau)} = P_1\, V^{(1)} - \frac{1 - P_1}{3}\, V^{(1)} = e^{-4k\tau}\, V^{(1)} .
  \label{eq:memory}
\end{equation}
The memory of the initial orientation thus decays on the time scale $\tau_c = 1/(4k)$, the same for every initial orientation. The rate $4k$ exceeds the escape rate $3k$ because hops back into the initial orientation also drive its occupation towards equilibrium.

For the fast regime, $\tau_c$ must be short compared with the time needed to resolve the splitting, i.e.\ $\tau_c = 1/(4k) \lesssim \SI{0.25}{\nano\second}$, which requires $k \gtrsim \SI{1e9}{\per\second}$. By \autoref{eq:htst}, a lower bound on the rate is an upper bound on the barrier, $E_a \lesssim k_B T \ln(\nu^{*}/k)$. For $\nu^{*} \approx \SI{1}{\tera \hertz}$ of the order of phonon frequencies, and $k_B T \approx \SI{25}{\milli\electronvolt}$ at room temperature, the fast regime requires $E_a \lesssim \SI{170}{\milli \electronvolt}$.

\subsection{Spectral Shape}

The line center follows from the time-averaged EFG, whose mean over the four orientations vanishes. Over a finite time $t$, however, a nucleus visits only a finite number of orientations, so its time-averaged EFG deviates from zero by an amount that differs from nucleus to nucleus, leading to a broadening of the unsplit line. To make it quantitative, we have to consider the phase carried by the ground--isomer coherence that the laser creates in the density matrix of the nuclear spin, which we describe in the basis of the six ground sublevels ($I_g = 5/2$) followed by the four isomer sublevels ($I_m = 3/2$). It has four blocks: the ground block $\rho^{gg}$ ($6\times6$), the isomer block $\rho^{ee}$ ($4\times4$), and the ground--isomer coherences $\rho^{eg}$ ($4\times6$) and $\rho^{ge} = (\rho^{eg})^\dagger$.

The orientation enters through the hop model above: instead of a probability $P_n$ for each orientation, we attach to each orientation $n$ the spin density matrix $\rho_n$ of the defects found there. In orientation $n$, the nucleus feels the quadrupole Hamiltonian $H_n = H_Q(V_n)$, which acts within each manifold and is therefore block-diagonal, $H_n = \mathrm{diag}(H^g_n, H^e_n)$. We write all four $H_n$ in the same crystal basis; they share their eigenvalues but not their eigenvectors. Frequencies are measured from the unsplit line, so the isomer energy is omitted.

Each defect is in one definite orientation at any time. We therefore describe the ensemble by four $10\times10$ matrices $\rho_n$, the density matrix summed over the defects in orientation $n$ and divided by the total number of defects, so that $\Tr \rho_n$ is the population of orientation $n$. Since the quadrupole splittings ($\sim\SI{e-7}{\electronvolt}$) are negligible against $k_BT$, the ground sublevels are equally populated and, before excitation,
\begin{equation}
  \rho_n =
  \begin{pmatrix}
    \tfrac{1}{24}\,1_6 & 0 \\
    0 & 0_4
  \end{pmatrix}
  \qquad\text{for all } n .
  \label{eq:rho_thermal}
\end{equation}
This state commutes with every $H_n$ and is the same in all orientations, so it is stationary.

The laser couples to the nuclear magnetic moment, $H_L = -\boldsymbol{\mu}\cdot\vb{B}(t)$, with $\vb{B}(t) = B_0\,\hat{\vb{e}}\cos\omega t$. The static blocks of $\boldsymbol{\mu}$ are far off resonance and are dropped. What remains is
\begin{equation}
  H_L(t) = b(t)
  \begin{pmatrix}
    0_6 & T^\dagger \\
    T & 0_4
  \end{pmatrix},
  \qquad T = (\hat{\vb{e}}\cdot\boldsymbol{\mu})^{eg},
  \label{eq:HL}
\end{equation}
with $b(t) = -B_0\cos\omega t$. The $4\times6$ matrix $T$ contains the M1 matrix elements, given by Clebsch--Gordan coefficients. Since the polarization is fixed in the crystal frame, $H_L$ is the same in every orientation.

To first order, a short pulse acting on the state~\autoref{eq:rho_thermal} creates a ground--isomer coherence,
\begin{equation}
  \rho^{eg}_n = \varepsilon\,T, \qquad \varepsilon = -\frac{i}{24\hbar}\int b(t)\,e^{i\omega_0t}\,\dd t,
  \label{eq:kick}
\end{equation}
with $\rho^{ge}_n = \varepsilon^*T^\dagger$ and unchanged populations. Only the resonant component of the pulse contributes, and the coherence is the same in all orientations. To second order, the field converts this coherence into isomer population. Taking the trace of the isomer block of the von Neumann equation gives the excitation rate
\begin{equation}
  \dv{P_e}{t} = -\frac{2b(t)}{\hbar}\,\Im\sum_n\langle T,\rho^{eg}_n(t)\rangle,
  \label{eq:rate}
\end{equation}
where $\langle X,Y \rangle = \Tr(X^\dagger Y)$ and $P_e = \sum_n \Tr \rho^{ee}_n$. The rate is of second order in the field, but it requires only the first-order coherence.  The measurement thus consists of three stages: the field creates the coherence $\varepsilon T$, the coherence evolves, and the field reads it out through the same $T$. In general, the line spectrum is proportional to the Fourier transform of the coherence function. If the coherence decays as an exponential, the resulting shape is a Lorentzian with a FWHM $\Gamma = \tfrac{1}{\pi T_2}$. In the density matrix formalism, the coherence can be read out from the off-diagonal elements, and we will show that the decay closely follows the result of \autoref{eq:memory}.

The rate equation for $P_1$ now becomes an equation of motion for the $\rho_n$, with the same hop terms. Without hops, the coherence block of orientation $n$ obeys $\dv*{\rho^{eg}_n}{t} = -\tfrac{i}{\hbar}(H^e_n\rho^{eg}_n - \rho^{eg}_nH^g_n)$, which follows from the von Neumann equation because $H_n$ is block-diagonal. The orientation of a defect jumps at random, at the rate $k$ to each of the three other orientations. The jumps are classical, thermally activated and Markovian, and they are sudden on the nuclear time scale, so the spin state is carried over unchanged. In a time step $\dd t$, a defect found in orientation $n$ either stayed there, with probability $1 - 3k\,\dd t$, or arrived from another orientation $m$, with probability $k\,\dd t$ each. To first order in $\dd t$, this gives the stochastic Liouville equation~\cite{Kubo1963}
\begin{equation}
  \dv{\rho_n}{t} = -\frac{i}{\hbar}\comm{H_n}{\rho_n} - 3k\,\rho_n + k\sum_{m\neq n}\rho_m ,
  \label{eq:sle}
\end{equation}
in which the hop terms are the rate equation for the orientation populations, applied to the full spin state. We obtain the same result by a treatment of the master equation in Lindblad form~\cite{Lindblad1976On} with jump operators $L_{n \leftarrow m} = \sqrt{k} \ket*{\vb{s}^{(n)}} \bra*{\vb{s}^{(m)}} \otimes 1_{10}$, whose gain and loss terms reproduce the hop terms of \autoref{eq:sle} block by block.

The hop terms act on all blocks alike, so the coherence blocks evolve among themselves. To solve \autoref{eq:sle}, we use the Liouville-space formulation~\cite{Mukamel1995}: each density matrix is written as a vector, and each linear operation on density matrices as a matrix acting on that vector. We flatten each $4\times6$ coherence block by stacking its columns, $x_n = \mathrm{vec}(\rho^{eg}_n)$, and write $t = \mathrm{vec}(T)$. Using $\mathrm{vec}(AXB) = (B^{T}\otimes A)\,\mathrm{vec}(X)$, the coherent term becomes the $24\times24$ matrix
\begin{equation}
  \mathcal{L}_n = -\frac{i}{\hbar}\qty(1_6\otimes H^e_n - (H^g_n)^{T}\otimes 1_4).
  \label{eq:Ln}
\end{equation}
Collecting the four orientations in $x = (x_1, x_2, x_3, x_4)$, \autoref{eq:sle} reads $\dv*{x}{t} = Mx$ with
\begin{equation}
  M =
  \mqty(
    \mathcal{L}_1 - 3k & k & k & k \\
    k & \mathcal{L}_2 - 3k & k & k \\
    k & k & \mathcal{L}_3 - 3k & k \\
    k & k & k & \mathcal{L}_4 - 3k
  ),
  \label{eq:M}
\end{equation}
where each entry is a $24\times24$ block and $k$ stands for $k\,1_{24}$. The pulse of \autoref{eq:kick} prepares $x(0) = \varepsilon\ket{T}$ with $\ket{T} = (t, t, t, t)$, and the sum in \autoref{eq:rate} is the readout $\braket{T}{x(t)} = \varepsilon\bra{T}e^{Mt}\ket{T}$.

A single pulse leaves $P_e$ fixed once the field is gone; a line requires a continuous drive. We treat the drive as a sequence of weak kicks: each interval $\dd t'$ creates a coherence proportional to $b(t')\ket{T}$, which evolves freely until it is read out at time $t$. By linearity the contributions add. Keeping only the resonant part of $b(t') = -B_0\cos\omega t'$ (rotating-wave approximation~\cite{Allen1975}) and averaging over an optical cycle, \autoref{eq:kick} and \autoref{eq:rate} give
\begin{equation}
  \expval{\dv{P_e}{t}} = \frac{B_0^2}{48\hbar^2}\,\Re\int_0^\infty e^{i\tau\Delta}\,\bra{T}e^{M\tau}\ket{T}\,\dd\tau ,
\end{equation}
with the detuning $\Delta = \omega - \omega_0$. The factor $-i$ in $\varepsilon$ turns the imaginary part in \autoref{eq:rate} into a real part. Since every coherence eventually decays, the integral can be carried out, and the line shape is~\cite{Kubo1957,Mukamel1995}
\begin{equation}
  I(\Delta) \propto \Re\bra{T}\qty(-i\Delta - M)^{-1}\ket{T},
  \label{eq:resolvent}
\end{equation}
where $\Delta$ stands for $\Delta \, 1_{96}$.

\autoref{eq:resolvent} becomes transparent in the eigenbasis of $M$. An eigenvector $\ket{r_j}$ with $M\ket{r_j} = \lambda_j\ket{r_j}$ keeps its shape during the evolution, $e^{Mt}\ket{r_j} = e^{\lambda_jt}\ket{r_j}$; we call it a mode of the coherence. Since $M$ is not Hermitian, its eigenvectors are not orthogonal; the coefficients of a vector in this basis are obtained with the dual vectors $\bra{l_j}$, the rows of the inverse of the eigenvector matrix, which satisfy $\braket{l_j}{r_i} = \delta_{ij}$. Writing $M = \sum_j\lambda_j\op{r_j}{l_j}$, \autoref{eq:resolvent} becomes
\begin{equation}
  I(\Delta) \propto \Re\sum_j\frac{w_j}{-i\Delta - \lambda_j},
  \qquad
  w_j = \frac{\braket{T}{r_j}\braket{l_j}{T}}{\braket{T}{T}} ,
  \label{eq:modes}
\end{equation}
with $\sum_jw_j = 1$. The weight $w_j$ is the product of the excitation of mode $j$ by the prepared coherence, $\braket{l_j}{T}$, and its detection through the same operator, $\braket{T}{r_j}$. Writing $\lambda_j = -\gamma_j - i\Omega_j$, each mode with a real weight contributes a Lorentzian at $\Delta = \Omega_j$ with full width at half maximum $\gamma_j/\pi$: the imaginary part of an eigenvalue sets the position of a line, its real part the width, and the weight its strength. Complex weights, which arise because $M$ is not Hermitian, make the line asymmetric. The spectrum is thus determined by the eigenvalues of $M$ and by how $\ket{T}$ is shared among the modes.

By \autoref{eq:modes}, the imaginary parts of the eigenvalues of $M$ set the line positions and the real parts the widths. To see which process supplies which, we split $M = D + K$. The coherent part $D = \mathrm{diag}(\mathcal{L}_1, \dots, \mathcal{L}_4)$ acts within each orientation. In the eigenbasis of orientation $n$, a single transition $\op{e_i}{g_j}$ is an eigenvector of $\mathcal{L}_n$ with eigenvalue $-i\omega_{ij}$, where $\omega_{ij} = (E^e_i - E^g_j)/\hbar$ is the transition frequency. The eigenvalues of $D$ are therefore purely imaginary: alone, $D$ produces lines at the transition frequencies, with zero width. The hop part
\begin{equation}
  K = k\mqty(
    -3 & 1 & 1 & 1 \\
    1 & -3 & 1 & 1 \\
    1 & 1 & -3 & 1 \\
    1 & 1 & 1 & -3
  )\otimes 1_{24}
  \label{eq:K}
\end{equation}
moves coherence between orientations without acting on the spin. It is real and symmetric, so its eigenvalues are real. The two parts do not commute and the eigenvalues of $M$ are therefore not sums of those of $D$ and $K$. They are close to those of $D$ when $k$ is small compared with the line frequencies, and close to those of $K$ when it is large; in each case the other part provides a correction.

To see how $D$ and $K$ act on the prepared coherence, we distinguish two kinds of vectors $x = (x_1, x_2, x_3, x_4)$. A vector is uniform if all four blocks are equal, $x = (u, u, u, u)$: the defects in all orientations carry the same coherence. Since the polarization is fixed in the crystal frame, the prepared vector $\ket{T} = (t, t, t, t)$ is uniform. A vector is sum-zero if its blocks add up to zero, $\sum_nx_n = 0$. The readout $\braket{T}{x} = \braket{t}{\textstyle\sum_nx_n}$ depends only on the sum of the blocks, so sum-zero vectors are invisible to the laser. More generally, a sum-zero vector $y$ is orthogonal to every uniform vector $U = (u, u, u, u)$, since $\braket{U}{y} = \braket{u}{\textstyle\sum_ny_n} = 0$. Every vector splits uniquely into a uniform part, with all blocks equal to the average $\bar x = \frac14\sum_nx_n$, and a sum-zero part with blocks $x_n - \bar x$.

Block $n$ of $Kx$ is $(Kx)_n = k\sum_{m\neq n}x_m - 3k\,x_n = k\sum_mx_m - 4k\,x_n$: the gain from the other orientations minus the loss to them. For a uniform vector this vanishes, and for a sum-zero vector it equals $-4k\,x_n$. The eigenvalues of $K$ are therefore $0$ on the $24$-dimensional uniform subspace and $-4k$ on the $72$-dimensional sum-zero subspace. In particular, $K\ket{T} = 0$: the hops alone leave the prepared coherence unchanged and cannot broaden the line. A width requires a process that moves coherence out of the uniform subspace, into the part that the hops destroy. This process is the coherent evolution $D$.

The coherent part acts on each block with its own $\mathcal{L}_n$. Applied to a uniform vector $U = (u, u, u, u)$, it gives $DU = (\mathcal{L}_1u, \dots, \mathcal{L}_4u)$, whose blocks add up to $(\sum_n\mathcal{L}_n)\,u$. This vanishes because $\mathcal{L}_n$ is linear in $V_n$ and the four EFG tensors sum to zero. $D$ therefore maps every uniform vector into the sum-zero subspace. Since sum-zero vectors are orthogonal to uniform ones, $\bra{U'}D\ket{U} = 0$ for any two uniform vectors. In particular, it moves the prepared coherence $\ket{T}$ entirely into the subspace that the hops destroy.

Without hops, $M = D$, whose eigenvalues $-i\omega$ are purely imaginary: by \autoref{eq:modes}, every line has zero width. Since $D$ is anti-Hermitian, the weights are real and positive. Each orientation has $24$ transitions but only six distinct frequencies, each shared by four transitions. Transitions of equal frequency form one line, labeled by $\ell$, and we call the total weight of line $\ell$ its strength $s_\ell$ (see \autoref{tab:slow} for numerical values of $s_\ell$). In the limit $k \to 0^+$,
\begin{equation}
  I(\Delta) \propto \sum_\ell s_\ell\,\delta(\Delta - \omega_\ell) ,
  \label{eq:static}
\end{equation}
the static spectrum, since each defect keeps its static Hamiltonian. One of the six distinct transition frequencies requires $\abs{\Delta m} \geq 2$ relative to the defect axis and has zero strength, so five lines appear.

For slow hops, we treat $K$ as a perturbation of $D$. If $\ket{v}$ is an eigenvector of $D$ with eigenvalue $\lambda^{(0)}$, first-order perturbation theory gives
\begin{equation}
  \lambda \approx \lambda^{(0)} + \frac{\mel{v}{K}{v}}{\braket{v}{v}};
\end{equation}
for a degenerate eigenvalue, this is the mean of the corrected eigenvalues, weighted by the components of $\ket{v}$. To apply this, we write $\ket{T}$ as a sum of five bright eigenvectors of $D$, grouped by frequency: $\ket{T} = \sum_\ell\ket{T_\ell}$ with $D\ket{T_\ell} = -i\omega_\ell\ket{T_\ell}$. By \autoref{eq:modes}, the line at $\omega_\ell$ comes from $\ket{T_\ell}$ alone. Block $n$ of $\ket{T_\ell}$ contains the M1 matrix elements of the transitions of line $\ell$, quantized along the axis of orientation $n$. For the line $(3/2, 5/2)$, for example, these are the two transitions $\ket{g, \pm5/2}\to\ket{e, \pm3/2}$. Since the four axes differ, the four blocks differ: although $\ket{T}$ is uniform, $\ket{T_\ell}$ is not.

We split $\ket{T_\ell}$ into its uniform part, whose blocks are the average of the four blocks, and its sum-zero part. We also split $K = -3k + K_\mathrm{off}$ into the loss term, which multiplies every block by $-3k$, and the gain term $K_\mathrm{off}$, the off-diagonal blocks of \autoref{eq:K}. $K_\mathrm{off}$ multiplies the uniform part by $3k$ and the sum-zero part by $-k$, and the two parts are orthogonal. With $u_\ell$ the fraction of $\norm{T_\ell}^2$ in the uniform part, the first-order correction is $-3k + 3k\,u_\ell - k\,(1 - u_\ell)$, and
\begin{equation}
  \lambda_\ell \approx -i\omega_\ell - 4k\,(1 - u_\ell) .
  \label{eq:slow}
\end{equation}

The fraction $u_\ell$ follows from the M1 matrix elements and the four axis directions alone, and is independent of the size of the EFG. For the line $(3/2, 5/2)$, the four blocks have equal length, and their average retains $u_\ell = 19/54$ of the squared length; the line broadens to $4k\cdot\frac{35}{54}/\pi = \frac{70}{27}\,k/\pi$. For the five lines, $u_\ell$ lies between $0.13$ and $0.38$, and the widths between $2.49\,k/\pi$ and $3.48\,k/\pi$ (\autoref{tab:slow}). The approximation holds while these widths are small compared with the spacing between neighboring lines.
\begin{table}[htb]
  \caption{Strength $s_\ell$, uniform fraction $u_\ell$ and slow-regime width $\mathrm{FWHM}_\ell = 4(1-u_\ell)\,k/\pi$ (\autoref{eq:slow}) of the five lines, labeled by $(\pm m_{\text{is}}, \pm m_{\text{g}})$ with respect to the defect axis. The values are independent of the size of the EFG and of the polarization.}
  \label{tab:slow}
  \begin{ruledtabular}
  \begin{tabular}{llrrr}
    line & $(\pm m_{\text{is}}, \pm m_{\text{g}})$ & $s_\ell$ & $u_\ell$ & $4(1-u_\ell)$ \\
    \hline
    b & $(3/2, 5/2)$ & $0.333$ & $0.352$ & $2.593$ \\
    a & $(1/2, 3/2)$ & $0.200$ & $0.315$ & $2.741$ \\
    c & $(1/2, 1/2)$ & $0.300$ & $0.377$ & $2.494$ \\
    d & $(3/2, 3/2)$ & $0.133$ & $0.222$ & $3.111$ \\
    e & $(3/2, 1/2)$ & $0.033$ & $0.130$ & $3.481$ \\
  \end{tabular}
  \end{ruledtabular}
\end{table}

For fast hops, we treat $D$ as a perturbation of $K$. The prepared vector $\ket{T}$ is uniform, so the unperturbed eigenvalue is $0$: without the coherent evolution, the line would sit at $\Delta = 0$ with zero width. The first-order correction $\bra{T}D\ket{T}/\braket{T}{T}$ vanishes, because $D$ maps uniform vectors into the sum-zero subspace. To second order, an eigenvalue $\lambda^{(0)}$ of $K$ with eigenvector $\ket{v}$ becomes
\begin{equation}
  \lambda \approx \lambda^{(0)} + \frac{\bra{v}D\,(\lambda^{(0)} - K)^{-1}D\ket{v}}{\braket{v}{v}} ,
\end{equation}
where $(\lambda^{(0)} - K)^{-1}$ acts on the other eigenspaces of $K$; for a degenerate $\lambda^{(0)}$, this is again the mean of the corrected eigenvalues, weighted by the components of $\ket{v}$. Since $D\ket{T}$ lies in the sum-zero subspace, where $K = -4k$, and $D$ is anti-Hermitian,
\begin{equation}
  \lambda \approx \frac{\bra{T}D\,D\ket{T}}{4k\,\braket{T}{T}} = -\frac{1}{4k}\,\frac{\norm{DT}^2}{\norm{T}^2} .
\end{equation}
Expanding $\ket{T}$ in the orthonormal eigenvectors of $D$, each component is multiplied by $-i$ times its frequency, and the weights of the components are the line strengths. Hence
\begin{equation}
    \norm{DT}^2/\norm{T}^2 = \sum_\ell s_\ell\,\omega_\ell^2 \equiv M_2,
    \label{eq:M2}
\end{equation}
the second moment of the static spectrum~\cite{VanVleck1948The}, and
\begin{equation}
  \lambda \approx -\frac{M_2}{4k}.
  \label{eq:fast}
\end{equation}
The line is centered at $\Delta = 0$, and its width decreases as the hops become faster. The coherent evolution moves coherence out of the uniform subspace; the hops destroy it there within a time $1/(4k)$. The faster the hops, the shorter this time, and the narrower the line. This is the motional-narrowing result of \textcite{Kubo1954}. It holds while the correction is small compared with the gap $4k$, i.e.\ for $\sqrt{M_2} \ll 4k$.

Because the eigenvalue $0$ of $K$ is $24$-fold degenerate, $\ket{T}$ is not an exact eigenvector of $M$: the second-order correction is the $24\times24$ matrix $\frac{1}{4k}\cdot\frac14\sum_n\mathcal{L}_n^2$ on the uniform subspace, and \autoref{eq:fast} gives the mean of its eigenvalues as seen by $\ket{T}$. Two of them carry nearly all the weight: $0.953\,M_2/(4k)$ with $97.8\,\%$ and $3.12\,M_2/(4k)$ with $2.2\,\%$. The line is therefore a narrow Lorentzian with weak broad wings, and its full width at half maximum is $c\,M_2/(4\pi k)$ with $c = 0.958$.

\begin{figure}[htb]
    \centering
    \includegraphics[width=1.0\linewidth]{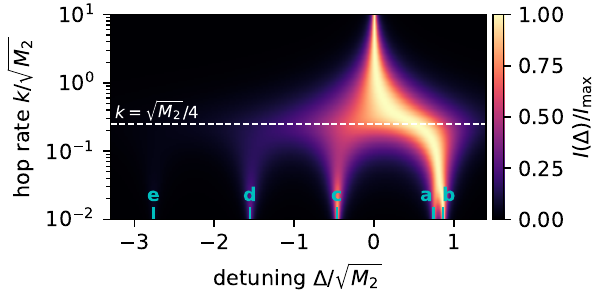}
    \caption{Spectrum $I(\Delta)$ from \autoref{eq:resolvent} versus the hop rate $k$, normalized to its maximum at each $k$. Frequencies and rates are in units of $\sqrt{M_2}$, so the map holds for any EFG. The static lines a--e (ticks) broaden, merge near $k \approx \sqrt{M_2}/4$ (dashed), and narrow into a single centered line. The dark line f lies outside the plotted range.}
    \label{fig:narrowing}
\end{figure}

Between the two limits, neither $D$ nor $K$ is small, and the spectrum must be computed from \autoref{eq:resolvent}, or equivalently from the eigenvalues and weights of $M$. The two limiting widths, roughly $4k$ for slow hops and $M_2/(4k)$ for fast hops, become equal at $k \approx \sqrt{M_2}/4$, where the width is of order $\sqrt{M_2}/\pi$, the spread of the static lines. As $k$ increases through this crossover, the imaginary parts of the eigenvalues move from the static frequencies towards zero, so that the lines move together and merge. The real parts first grow and a single eigenvalue near zero takes over, narrowing again as $M_2/(4k)$. In the crossover the weights are complex, so the merging line is asymmetric. Measurements on both sides of this crossover thus yield the hop rate as a function of temperature, and hence the barrier and the prefactor, from experiment alone. \autoref{tab:regimes} and \autoref{fig:narrowing} summarize the regimes.  Other broadening mechanisms add to these widths, so that a measured width is an upper bound on the motional part. 

\begin{table}[htb]
  \caption{Line shape in the different regimes of the hop rate $k$.}
  \label{tab:regimes}
  \begin{ruledtabular}
  \begin{tabular}{lcl}
    regime & condition & $\mathrm{FWHM}$ \\
    \hline
    slow & $4k \ll \sqrt{M_2}$ & $4(1-u_\ell)\,k/\pi$\\
    crossover & $4k \sim \sqrt{M_2}$ & $\sim\sqrt{M_2}/\pi$, asymmetric \\
    fast & $4k \gg \sqrt{M_2}$ & $\sim \,M_2/(4\pi k)$  \\
  \end{tabular}
  \end{ruledtabular}
\end{table}

\section{Methods}\label{sec:methods}

\subsection{Experiment}

VUV absorption spectroscopy measurements were performed with two different crystal pieces, both stemming from the same \ch{^{229}Th:CaF_2} crystal ingot grown at TU Wien~\cite{Beeks2023Growth} named X2. 

At USTC, we used the X2-TF segment of the X2 \ch{^{229}Th:CaF_2} crystal, probed by a continuous-wave \SI{148}{\nano\meter} source~\cite{Wang2026SBO,Lal2025Continuous} in zero applied magnetic field and in about 1\,atm of static nitrogen. The \SI{148}{\nano\meter} light is referenced to an active hydrogen maser through a frequency comb~\cite{Wang2026Clock}; all frequencies are quoted at \SI{148}{\nano\meter}. The crystal was held between 288 and \SI{371}{\kelvin} (15 and \SI{98}{\degreeCelsius}) by a thermo-electric element and between 301 and \SI{473}{\kelvin} (28 and \SI{200}{\degreeCelsius}) by a resistive heater, with the temperature read by a Pt100 probe on the holder and by a Pt1000 probe, respectively. The set point was held fixed during each scan. Scans step the laser in randomized order and compare the transmission at each frequency with a far-detuned reference in alternating \SI{10}{\milli\second} gates on one detector. We fit all spectra on the same footing with a Lorentzian plus a constant offset per scan. Scans taken at one temperature and in one optical state are fitted jointly, with a common width and center and a free amplitude and offset per scan; the quoted widths are the Lorentzian FWHM. The line center is the common center of these fits; a linear fit to all centers between \SIlist{288;473}{\kelvin} gives its temperature coefficient.

For the clock comparison the laser was locked to the unsplit O-center line (O line) by alternating between two detunings on either side of the line and holding the mean error signal at zero with a servo. The locks at \SI{301}{\kelvin} (\SI{28}{\degreeCelsius}) and \SI{473}{\kelvin} (\SI{200}{\degreeCelsius}) were analyzed from block-averaged beat notes between the locked laser and the comb. $\sigma_y = A\,\tau^{-1/2}$, with $\tau$ in seconds, is fitted for $\tau$ beyond five loop response times (the response times are \SI{165}{\second} and \SI{74}{\second}) and at least five independent intervals, by generalized least squares with the covariance from white-noise simulations of the same length; uncertainties are multiplied by $\sqrt{\chi^2/\mathrm{dof}}$. A lock during a continuous cooling run from 473 to \SI{383}{\kelvin} (200 to \SI{110}{\degreeCelsius}) gives an independent value of the temperature coefficient of the O-line center. The measurements at USTC were taken in two campaigns, in October and November 2026, with a realignment of the \SI{148}{\nano\meter} beam in between. The line centers of the two campaigns agree: a common linear temperature dependence with a free offset per campaign gives an offset of \SI{-12 \pm 30}{\kilo\hertz} between them, so the two thermometers agree to within \SI{2 \pm 4}{\kelvin}. The widths, in contrast, differ between the campaigns, and between scans after different realignments, beyond their errors. We account for this with a separate static width for each campaign (\autoref{sec:results}).

At TU Wien we use the same X2 crystal piece as in \cite{Morawetz2026,decol2026} with a cylindrical geometry (3.1(1)\,mm diameter and 4.2(1)\,mm length) that is oriented such that the laser traverses along the centerline. We perform absorption spectroscopy using an SBO-based continuous-wave 148\,nm laser~\cite{Lal2025Continuous} referenced through a frequency comb to a Cs-clock (Microchip Model 5071A). The \ch{^{229}Th:CaF_2} crystal is mounted on a cold finger inside a vacuum chamber with a pressure of $\approx\,6\times10^{-8}$\,mbar. A resistive heater and a Pt100 probe are used to stabilize and read the temperature. The temperature setpoint was held fixed during each scan such that temperature fluctuations remain below $\pm$0.1\,K. Each datapoint is recorded by differentially measuring the transmitted power on-resonance compared to the detected intensity at a fixed off-resonant reference frequency on the wing of the line~\cite{Morawetz2026}. We modulate between the two frequencies at 50\,Hz. The frozen lines are fitted with a Lorentzian plus a constant offset, with the line absorption at the reference frequency included in the model.

\subsection{Theory}

We used VASP~\cite{Kresse1993, Kresse1994, Kresse1996Efficient, Kresse1996Efficiency, Kresse1999} with the projector-augmented-wave method~\cite{bloechl1994,Kresse1999} (potentials F, Ca\_sv, Th) and the r$^2$SCAN functional~\cite{furness2020}, a plane-wave cutoff of \SI{800}{\electronvolt}, \texttt{PREC = Accurate} with \texttt{ADDGRID}, and electronic convergence to \SI{e-6}{\electronvolt} or tighter. The defect, a \ch{Th^{4+}} ion on a Ca site compensated by two fluorine interstitials (\ch{Th_{Ca}} + 2\,\ch{F_i}), was placed in a $2\times2\times2$ supercell of the conventional cubic cell (98 atoms) at the r$^2$SCAN lattice constant of bulk \ch{CaF_2}, $a_0 = \SI{5.4538}{\angstrom}$, and sampled at the $\Gamma$ point. Structures were relaxed at fixed cell to residual forces below \SI{5e-4}{\electronvolt\per\angstrom}, the \ch{C_{2v}} structure under its exact point symmetry. Total energies are from single points without symmetry (\texttt{ISYM = 0}).

The path of an edge hop (\autoref{sec:results}) was computed with the climbing-image nudged-elastic-band method~\cite{henkelmann2000} (VTST, five intermediate images, FIRE optimizer~\cite{bitzek2006,sheppard2008}, forces below \SI{0.01}{\electronvolt\per\angstrom}) in a $2\times2\times2$ supercell (98 atoms). The barrier itself was evaluated all-electron, from self-consistent r$^2$SCAN single points of the PAW-relaxed \ch{C_{3v}} minimum and \ch{C_{2v}} saddle point with WIEN2k~\cite{Blaha2020WIEN2k} linked to Libxc~\cite{Lehtola2018Recent} (muffin-tin radii \SI{2.0}{\bohr} for all atoms, $R_\mathrm{MT}K_\mathrm{max} = 8.5$, checked against 7.5, $\Gamma$ point as in the PAW calculations). Because both structures are stationary points, errors in the PAW geometries enter the energy difference only at second order. The change from the $2\times2\times2$ to a $3\times3\times3$ supercell (326 atoms), computed with VASP at $a = \SI{5.463}{\angstrom}$, was added to this value. The remaining finite-size change beyond $3\times3\times3$, estimated from $E_a(L) = E_a(\infty) + C/L^3$, is included in the uncertainty rather than in the value, together with the residual basis-set dependence of the all-electron barrier and the dependence of the relaxed geometry on the Ca PAW dataset. To calibrate the functional for fluorine migration, the barrier of a single \ch{F^-} vacancy hop along $\langle100\rangle$ in pristine \ch{CaF_2} ($2\times2\times2$ supercell at $a_0$, three images) was computed with the same settings, and with HSE06~\cite{heyd2003,krukau2006} single points at the r$^2$SCAN initial state and saddle point.
  
$\Gamma$-point force constants of the \ch{C_{3v}} minimum and the \ch{C_{2v}} saddle point were computed by finite differences (\SI{0.01}{\angstrom}) with phonopy~\cite{togo2023A, togo2023B}, after subtracting the residual forces of the undisplaced cells. The attempt frequency per path follows from Vineyard's expression, \autoref{eq:vineyard}~\cite{vineyard1957}. The saddle point has a single imaginary mode (\SI{2.42}{\tera\hertz}\,i), whose eigenvector overlaps by 0.90 with the mass-weighted \ch{C_{3v}}$\to$\ch{C_{2v}} displacement, confirming that it is the reaction coordinate of the hop. Quantum harmonic partition functions (which include the zero-point-energy difference) and the Wigner tunneling factor~\cite{wigner1932} change the effective Arrhenius parameters between \SIlist{150;450}{\kelvin} by \SI{2}{\percent} in $\nu^*$ and \SI{1.3}{\milli\electronvolt} in $E_a$, so we use the classical harmonic value.
  
Electric field gradients at the Th nucleus were calculated in VASP with the PAW reconstruction, which we use for EFG differences of supercell sizes. The absolute value was evaluated all-electron, with the same WIEN2k r$^2$SCAN calculation of the $2\times2\times2$ \ch{C_{3v}} cell at $a_0$, to which the $2\times2\times2\to3\times3\times3$ change from VASP was added. Zero-point vibrational averaging, the remaining finite-size change beyond $3\times3\times3$, the difference between $a_0$ and the experimental $a(\SI{6}{\kelvin})$, and the Ca PAW geometry enter the uncertainty, not the value. Since $\Delta\nu$ is computed from the measured $V_{zz}$, the calculated EFG serves only as a consistency check. The frozen-orientation lines and their second moment $M_2$ follow from the quadrupole Hamiltonian with the measured $V_{zz}$ and $\eta$; $\Delta\nu = \sqrt{M_2}/2\pi$ denotes their rms spread. For every simulated quantity, the uncertainties are combined in quadrature; contributions known only in sign (functional, anharmonicity) are quoted separately as one-sided bounds.

Hop rates were also obtained from molecular dynamics with a kernel-based machine-learned force field (MLFF) trained on the fly in VASP~\cite{jinnouchi2019} on r$^2$SCAN data at the settings above (descriptor cutoffs \SI{8}{\angstrom} radial and \SI{5}{\angstrom} angular). Training started from 202 frames of earlier \emph{ab initio} MD at \SIlist{298;375;450}{\kelvin}, continued on the fly at \SI{650}{\kelvin} for the defect cell and for bulk \ch{CaF_2} and at \SI{450}{\kelvin} for the defect cell (Langevin thermostat), and ended with a refit of all 686 reference configurations. The force field was validated against DFT forces on held-out frames and against the static barrier.

Production runs used the $2\times2\times2$ cell at the experimental lattice constant $a(T)$ of bulk \ch{CaF_2}~\cite{Batchelder1964Lattice, Bailey1967The, Browder1969Low, Browder1977Thermal, Ballard1978Measurements, Kuzmin1979Heat, White1980Thermal, Hazen1981Calcium, Roberts1986Thermal}, a time step of \SI{2}{\femto\second} and the stochastic velocity-rescaling thermostat~\cite{bussi2007} (time constant \SI{1}{\pico\second}), which does not damp individual vibrations. We ran 640 replicas of \SI{0.5}{\nano\second} at eleven temperatures from \SIrange{175}{573}{\kelvin}, with more replicas at lower temperatures, and discarded the first \SI{20}{\pico\second} of each.

Every \SI{20}{\femto\second}, the ten-fluorine shell around Th was compared with the eight orientation templates of the relaxed \ch{C_{3v}} structure, each labeled by its empty cube corner $s\in\{\pm1\}^3$, with the score $\expval{\exp(-d^2/2\sigma^2)}$ over the template sites ($d$: distance to the nearest F, $\sigma = \SI{0.35}{\angstrom}$). A hop was counted when another template scored above \num{0.6} while the current one fell below \num{0.4}; this hysteresis excludes recrossings. The number of sign changes of $s$ gives the hop type (edge, face diagonal, body diagonal).

The widths of both regimes are fitted together with the rate $k = \nu^* \exp(-E_a/k_\mathrm{B}T)$ and the limiting expressions of \autoref{tab:regimes}: ten widths of line b between \SIlist{99;108}{\kelvin} in the slow limit and 22 widths of the unsplit line between \SIlist{288;473}{\kelvin} in the fast limit, with $M_2$ fixed to the value from the frozen lines. The free parameters are $E_a$, $\log_{10}\nu^*$, the static width $W_{b0}$ of line b and the static widths $W_0$ of the two campaigns; their uncertainties follow from the covariance matrix. The systematic uncertainty from thermometry is the change of the fitted parameters when all cold temperatures are shifted by \SI{\pm 5}{\kelvin}; the same shift of the hot temperatures changes $E_a$ by less than \SI{1.5}{\milli\electronvolt}. The crossover temperature and its statistical uncertainty follow from Monte Carlo sampling of $(E_a, \log_{10}\nu^*)$ with the fit covariance.
 
\section{Results}
\label{sec:results}

\subsection{Spectra}

\begin{figure*}[b]
    \centering
    \includegraphics[width=1.0\linewidth]{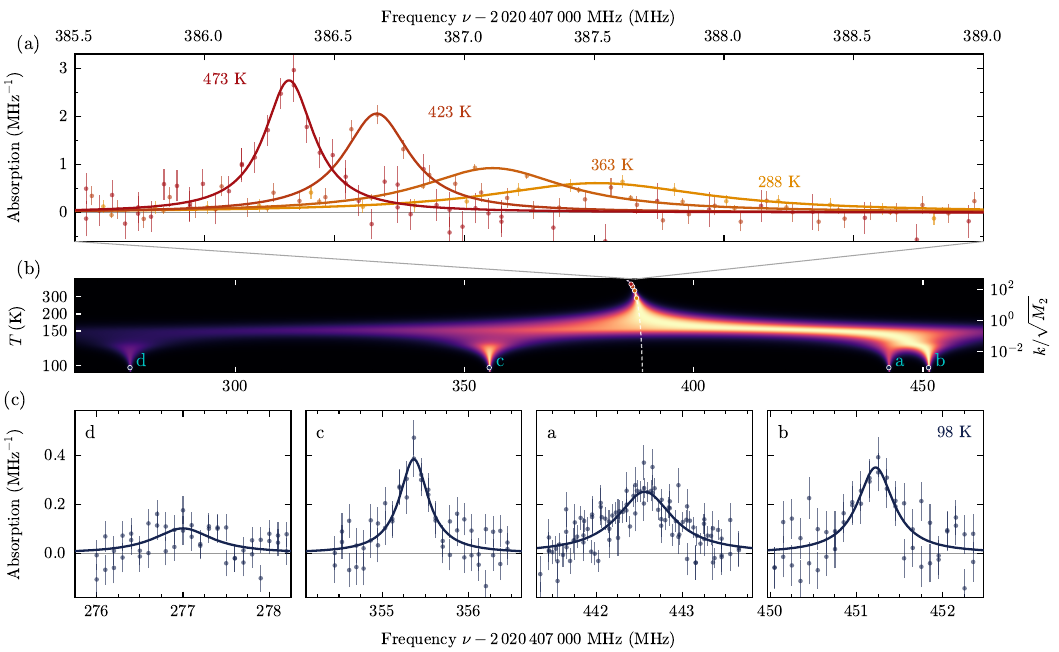}
\caption{Motional narrowing of the O-center spectrum. All frequencies are given relative to \SI{2020407000}{\mega\hertz}. (a)~Unsplit line at \SIlist{288;363;423;473}{\kelvin} (amber to red, \SIrange{15}{200}{\degreeCelsius}), recorded on the X2 crystal. Points show the absorption after subtraction of a constant offset, each spectrum divided by its fitted line area, so that all lines have unit area and the peak height is $2/(\pi\Gamma)$. At \SIlist{363;423}{\kelvin}, three scans are averaged in frequency bins. Lines are Lorentzian fits with FWHM \SIlist{1040 \pm 260;687 \pm 69;309 \pm 31;231 \pm 24}{\kilo\hertz}. Line centers are the measured absolute frequencies; between \SIlist{288;473}{\kelvin} the center shifts by \SI{-6.87 \pm 0.14}{\kilo\hertz\per\kelvin}. (b)~Calculated spectrum for reorientation of the center among its four $\langle 111 \rangle$ orientations, as a function of temperature (left axis) through the fitted hop rate $k(T)$ per edge path, with the measured $ \Delta \nu = \sqrt{M_2}/2\pi = \SI{72.10}{\mega\hertz}$ and the measured center shift. Each temperature row is normalized to its maximum. The dashed line traces the center of the unsplit line, $\nu_0(T)$, continued linearly with the measured shift down to $\nu_0 = (a + 2b + 2c + d)/6$ at \SI{98}{\kelvin}, the first moment of the frozen spectrum. (c)~The four frozen lines $d$, $c$, $a$ and $b$ at \SI{98}{\kelvin}. Lines are Lorentzian fits with FWHM \SIlist{830 \pm 490;405 \pm 75;780 \pm 140;504 \pm 124}{\kilo\hertz}; line $a$ shows two scans with a joint fit (common line, offset per scan). Note the different frequency scales of (a) and (c): the narrowed lines in (a) are comparable to or narrower than the frozen lines. The absorption is divided by one common factor, chosen so that the fitted areas of the four lines sum to the calculated strength $\sum s_l = 0.967$ of these lines; the strengths of all six transitions sum to 1. The resulting areas, \numlist{0.135 \pm 0.091;0.244 \pm 0.043;0.309 \pm 0.067;0.278 \pm 0.067} for $d$, $c$, $a$ and $b$, agree with the calculated $s_l$ within \num{1.6} standard deviations.}
    \label{fig:combined_spectra}
\end{figure*}

Experimentally, the O center shows four resolved quadrupole lines a--d below about \SI{110}{\kelvin}, where reorientation is slow (\autoref{fig:combined_spectra}c). The unsplit frequency follows directly from the measured lines, $\nu_0 = (\nu_a + 2\nu_b + 2\nu_c + \nu_d)/6 = \SI{2020407388.789(20)}{\mega\hertz}$ at \SI{98}{\kelvin}. We fit the line positions with the quadrupole Hamiltonian, taking the principal components $V_{zz}$ and $V_{yy}$ as free parameters. The ratio of the isomer and ground-state quadrupole moments is fixed to $Q_\mathrm{is}/Q_\mathrm{g} = \num{0.570034(9)}$, the mean of \textcite{Zhang2024Frequency,Morawetz2026}. The fit gives $V_{zz} Q_\mathrm{g} = \SI{-240.22(9)}{\elementarycharge\barn\volt\per\square\angstrom}$. With $Q_\mathrm{g} = \SI{3.11(2)}{\elementarycharge\barn}$~\cite{Porsev2021Precision}, this corresponds to $V_{zz} = \SI{-77.2(5)}{\volt\per\angstrom\squared}$ and $\eta = \num{0.027 \pm 0.010}$. For the ideal $C_{3v}$ center, DFT gives an axially symmetric EFG, $\eta = 0$, with $V_{zz} = \SI{-70.5 \pm 5.1}{\volt\per\angstrom\squared}$ along the $C_3$ axis. The weak fifth line e and the sixth line f, which is forbidden for an axially symmetric EFG, are predicted at \SI{2020407189.80 \pm 0.10}{\mega\hertz} and \SI{2020407616.78 \pm 0.10}{\mega\hertz}, respectively. We determine the second moment with \autoref{eq:M2}; its square root gives the rms spread of the static lines, $\Delta\nu = \sqrt{M_2}/2\pi = \SI{72.10 \pm 0.03}{\mega\hertz}$. The frozen lines are Lorentzian with widths of \SIrange{0.4}{0.8}{\mega\hertz} (\autoref{fig:combined_spectra}c). Between \SIlist{99;108}{\kelvin}, the width of line b increases from about \SIrange{0.6}{2.3}{\mega\hertz}, as expected when reorientation sets in (\autoref{fig:arrhenius}a); the separation into hopping and static contributions follows from the global fit in \autoref{fig:arrhenius}.

Above room temperature, fast reorientation averages the four lines into a single unsplit line within \SI{2.5}{\mega\hertz} of $\nu_0$. \autoref{fig:combined_spectra}a shows this line measured at \SIlist{288;363;423;473}{\kelvin} (\SIrange{15}{200}{\degreeCelsius}). With increasing temperature, its Lorentzian width decreases from \SI{1.04 \pm 0.26}{\mega\hertz} to \SI{0.23 \pm 0.02}{\mega\hertz}, and its center shifts by \SI{-6.87 \pm 0.14}{\kilo\hertz\per\kelvin} (linear fit to the measured line centers). \autoref{fig:combined_spectra}b connects the two regimes with the spectrum calculated from \autoref{eq:resolvent} for the measured $\sqrt{M_2}$ and the hop rate $k(T)$ fitted below.

\subsection{Reorientation Rate}

\begin{figure}[tbh]
    \centering
    \includegraphics[width=1.0\linewidth]{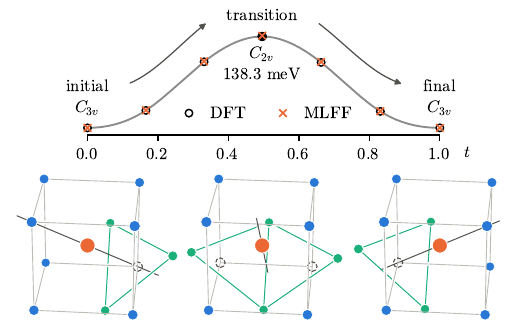}
    \caption{Reorientation of the O center along the minimum-energy path (MEP). Top: CI-NEB energy profile in the $2\times2\times2$ cell (circles) and the MLFF used for the MD (crosses) on the same images, versus the normalized path coordinate $t$, scaled to the corrected barrier of \SI{138.3}{\milli\electronvolt} (finite size $2\times2\times2 \to 3\times3\times3$ and all-electron check). Bottom: idealized sketches of the initial minimum ($C_3$ axis along $[11\bar{1}]$), the $C_{2v}$ saddle point ($C_2$ axis along $[01\bar{1}]$), and the final minimum ($C_3$ axis along $[\bar{1}1\bar{1}]$), each below its image on the path. Th is orange, F on the cube corners blue, displaced F green, and vacant corners are dashed.}
    \label{fig:path}
\end{figure}

Reorientation connects neighboring $\langle 111 \rangle$ orientations of the center through a $C_{2v}$ saddle point, in which the vacancy moves along one cube edge (\autoref{fig:path}). Each orientation connects to three others by such edge paths, and $k$ denotes the rate per path. The climbing image of the CI-NEB has exactly one imaginary mode, at \SI{2.42}{\tera\hertz}\,$i$, so it is a first-order saddle point. In the $2\times2\times2$ cell, the barrier is \SI{153.7}{\milli\electronvolt}. Going to the $3\times3\times3$ cell lowers it by \SI{15.7}{\milli\electronvolt}, and an all-electron calculation changes it by \SI{+0.3}{\milli\electronvolt}, giving $E_a = \SI{138.3}{\milli\electronvolt}$. The remaining uncertainty is one-sided: the extrapolation to an infinite cell, the basis-set convergence and the Ca pseudopotential can lower the barrier by up to \SI{18}{\milli\electronvolt}. The MLFF reproduces the DFT energies along the path to within \SI{1.4}{\milli\electronvolt} (\autoref{fig:path}). Hop rates from MLFF molecular dynamics between \SIlist{175;573}{\kelvin} follow an Arrhenius law with $E_a = \SI{135}{\milli\electronvolt}$ after the same cell-size shift, in agreement with the CI-NEB barrier. The attempt frequency is $\nu^* = \SI{4.2e12}{\per\second}$ from harmonic transition-state theory and $\nu^* = \SI{3.0e12}{\per\second}$ from the MD; the discrepancy reflects anharmonicity and recrossing, which harmonic transition-state theory neglects.

Experimental constraints limit the measurements to temperatures between about \SI{98}{\kelvin} and \SI{473}{\kelvin} (\SI{200}{\degreeCelsius}). At the low end, reorientation still broadens each frozen line by $W_\ell^\mathrm{hop} = 4k(1 - u_\ell)/\pi$ (\autoref{eq:slow}). At the high end, the unsplit line is still narrowing as $M_2/(4\pi k)$ (\autoref{eq:fast}). The static parts of the widths, $W_{\ell 0}$ and $W_0$, therefore cannot be read off the data alone.

\begin{figure}[htb]
\centering
\includegraphics[width=\linewidth]{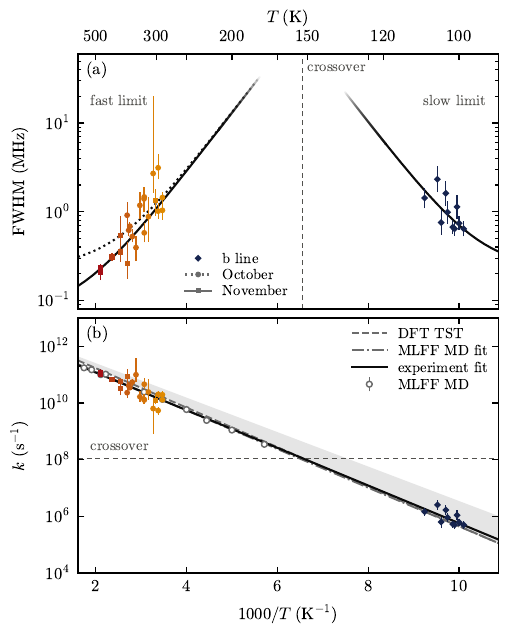}
\caption{Reorientation of the O center. (a)~Measured linewidths (FWHM) of the b line in the slow limit and of the unsplit line in the fast limit. Lines show the experimental fit: the slow-limit width $W = 0.824\,k + W_{b0}$ and the fast-limit width $W = 0.958\,\pi\Delta\nu^2/k + W_0$, with $\Delta\nu = \sqrt{M_2}/2\pi = \SI{72.10}{\mega\hertz}$ from the measured static lines and $W_0$ fitted per campaign. The lines fade out towards the crossover, where neither limit holds. (b)~Hop rate per edge path. Experimental rates are obtained from the widths in (a) by inverting these expressions with the fitted static widths; error bars contain the width errors only. MLFF MD rates come from hop counts in the $2\times2\times2$ cell (\SIrange{175}{573}{\kelvin}) and are shifted by the $2\times2\times2 \to 3\times3\times3$ barrier change of \SI{-15.7}{\milli\electronvolt}. Lines: experimental fit ($E_a = \SI{131.9 \pm 7.8}{\milli\electronvolt}$, $\nu^* = \SI{2.6e12}{\per\second}$); DFT transition-state theory ($E_a = \SI{138.3}{\milli\electronvolt}$, classical harmonic $\nu^* = \SI{4.2e12}{\per\second}$; the shaded band shows the one-sided systematic uncertainty from finite size, basis-set convergence and the Ca pseudopotential, down to $E_a = \SI{120.7}{\milli\electronvolt}$); Arrhenius fit to the MD rates ($E_a = \SI{135}{\milli\electronvolt}$, $\nu^* = \SI{3.0e12}{\per\second}$). Dashed lines mark the crossover $\sqrt{M_2}\,\tau_c = 1$ with $\tau_c = 1/(4k)$, i.e.\ $k_c = \sqrt{M_2}/4 = \SI{1.1e8}{\per\second}$ in (b) and $T_c = \SI{153}{\kelvin}$ for the experimental fit in (a).}
\label{fig:arrhenius}
\end{figure}

We therefore fit both regimes together (\autoref{fig:arrhenius}a), with $k = \nu^* \exp(-E_a/k_\mathrm{B}T)$. The widths of line b between \SIlist{99;108}{\kelvin} enter in the slow limit, $W_b = 0.824\,k + W_{b0}$, and the widths of the unsplit line between \SIlist{288;473}{\kelvin} enter in the fast limit, $W = 0.958\,\pi\Delta\nu^2/k + W_0$, with $\Delta\nu$ fixed to its measured value. The static width $W_0$ is fitted separately for the two campaigns: widths taken after different realignments of the \SI{148}{\nano\meter} beam scatter beyond their errors. The free parameters are $E_a$, $\nu^*$, $W_{b0}$ and the two values of $W_0$. The widths scatter about the fit by more than their error bars allow, so we enlarge all width errors by the factor $\sqrt{\chi^2/\mathrm{dof}} = 1.31$. The fit gives $E_a = \SI{131.9 \pm 7.8}{\milli\electronvolt}$ and $\nu^* = \SI{2.6e12}{\per\second}$, uncertain by a factor of 1.6. $E_a$ and $\nu^*$ are strongly correlated (0.91). The static widths are only weakly constrained: $W_{b0} = \SI{230 \pm 290}{\kilo\hertz}$, and $W_0 = \SI{240 \pm 140}{\kilo\hertz}$ (October) and \SI{70 \pm 60}{\kilo\hertz} (November). The crossover $\sqrt{M_2}\,\tau_c = 1$, at $k_c = \SI{1.1e8}{\per\second}$, lies at $T_c = \SI{153}{\kelvin}$, between the two data sets.

\autoref{fig:arrhenius}b compares the rates with theory. The experimental barrier lies within the one-sided uncertainty range of the DFT barrier, \SIrange{121}{138}{\milli\electronvolt}, and agrees with the MD value of \SI{135}{\milli\electronvolt}. The experimental attempt frequency is close to the MD value of \SI{3.0e12}{\per\second} and below the harmonic value of \SI{4.2e12}{\per\second}.

Together, the axially symmetric EFG of the frozen spectrum, with $V_{zz}$ within the DFT uncertainty, a single rate law describing both the broadening of line b and the narrowing of the unsplit line, and the agreement of the barrier and attempt frequency with CI-NEB and MD identify the observed process as reorientation of the $C_{3v}$ center by single jumps across the $C_{2v}$ saddle point.

\section{Discussion}\label{sec:disc-dft}

\subsection{Consequences for Clock Operation}

\begin{figure}[htb]
\centering
\includegraphics[width=\linewidth]{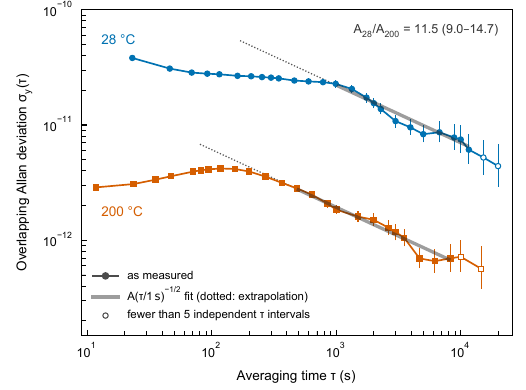}
\caption{Clock instability on the O line at \SI{301}{\kelvin} (\SI{28}{\degreeCelsius}; blue circles, \SI{16.6}{\hour}) and \SI{473}{\kelvin} (\SI{200}{\degreeCelsius}; vermilion squares, \SI{12.2}{\hour}): overlapping Allan deviation of the beat between the locked laser and the frequency comb, out of loop, without drift removal. Gray lines are fits of $\sigma_y = A\,\tau^{-1/2}$ beyond five loop response times (dotted where extrapolated); $A$ is a fit coefficient for this range of $\tau$, not the instability at \SI{1}{\second}. A separate fit with a free exponent gives $-0.49\pm0.11$ at \SI{473}{\kelvin}. Error bars are 68\,\% intervals from white-noise simulations of the same length; open symbols mark averaging times with fewer than five independent intervals. The two records were taken at different count rates.}
\label{fig:clock}
\end{figure}

The narrowing has a direct consequence for a clock locked to the O line. At USTC, the laser was locked to the O line (Methods) at \SI{301}{\kelvin} (\SI{28}{\degreeCelsius}) for \SI{16.6}{\hour} and at \SI{473}{\kelvin} (\SI{200}{\degreeCelsius}) for \SI{12.2}{\hour}, and the locked laser was measured against the frequency comb referenced to an active hydrogen maser~\cite{Wang2026Clock} (\autoref{fig:clock}). Fitting $\sigma_y(\tau) = A\,\tau^{-1/2}$ ($\tau$ in seconds) to the overlapping Allan deviation of both records beyond five loop response times gives $A = 7.0(6)\times10^{-10}$ at \SI{301}{\kelvin} and $6.1(5)\times10^{-11}$ at \SI{473}{\kelvin}, a ratio of $\num{11.5\pm1.4}$. The \SI{473}{\kelvin} record was taken at a lower \SI{148}{\nano\meter} count rate (3.0 against \SI{7.8}{\mega cps}); for shot-noise-limited locks, the ratio at equal count rate is $\num{18\pm2}$. The discriminator slopes of the two locks differ by a factor of $\num{15\pm3}$, consistent with this ratio. In a continuous cooling run between 383 and \SI{473}{\kelvin}, the O-line center shifted by \SI{-7.0 \pm 0.2}{\kilo\hertz\per\kelvin} after correction for the servo lag, consistent with the scans (Methods).

The reorientation rate decides which O-center spectrum an experiment sees (\autoref{fig:arrhenius}). Below about \SI{80}{\kelvin} (\SI{-193}{\degreeCelsius}), hopping adds less than \SI{10}{\kilo\hertz} to the frozen lines; at \SI{98}{\kelvin} (\SI{-175}{\degreeCelsius}) it still adds about \SI{350}{\kilo\hertz}. Near $T_c = \SI{153}{\kelvin}$ (\SI{-120}{\degreeCelsius}) the spectrum is broadened to about \SI{100}{\mega\hertz}, the order of the quadrupole splitting, and the O center is practically invisible. At \SI{196}{\kelvin} (\SI{-77}{\degreeCelsius}), where the D-center lines are insensitive to temperature to first order~\cite{Ooi2026Frequency}, the averaged O line is still about \SI{15}{\mega\hertz} wide. Above room temperature the hopping contribution narrows as $1/k$, to \SI{0.16}{\mega\hertz} at \SI{473}{\kelvin} (\SI{200}{\degreeCelsius}) and, extrapolated, about \SI{90}{\kilo\hertz} at \SI{573}{\kelvin} (\SI{300}{\degreeCelsius}), comparable to the static width $W_0 = \SI{70 \pm 60}{\kilo\hertz}$ of the November campaign. Independently of the narrowing, the line center shifts by \SI{-6.87 \pm 0.14}{\kilo\hertz\per\kelvin} between \SIlist{288;473}{\kelvin}, i.e.\ \num{-3.4e-12} per kelvin. Since the quadrupole splitting is averaged out, this is a pure isomer shift. A fractional uncertainty of $10^{-18}$ therefore requires temperature control at the \SI{0.3}{\micro \kelvin} level, more than ten times tighter than for the best D-center line~\cite{Higgins2025Temperature}.

\subsection{Reliability of the Measured Parameters}

The line frequencies are reproducible: repeated scans of the same line agree to within 1.2 times their errors. The widths are less reliable. Widths taken at the same temperature but after different realignments of the \SI{148}{\nano\meter} beam differ beyond their errors and the static widths of the two high-temperature campaigns (October, November) differ, $W_0 = \SI{240 \pm 140}{\kilo\hertz}$, and \SI{70 \pm 60}{\kilo\hertz}, respectively. We therefore treat $W_0$ and $W_{b0}$ as nuisance parameters that absorb static strain together with setup-dependent broadening, and do not interpret them further. The barrier is robust against these choices: alternative treatments of the campaigns, the background and the line shape give $E_a$ between \SIlist{128;132}{\milli\electronvolt}, within the statistical error. The dominant systematic is the temperature of the cold data, measured with a Pt100 sensor that is used below its specified range and is not calibrated against the crystal, so that its reading may differ from the crystal temperature by several kelvin. We take a rigid offset of up to \SI{\pm 5}{\kelvin} as a bound. Such an offset shifts $E_a$ by \SI{\pm 10}{\milli\electronvolt} and $\nu^*$ by a factor of 1.5; the same offset in the hot data changes $E_a$ by less than \SI{1.5}{\milli\electronvolt}. Our final values are therefore $E_a = \SI{131.9 \pm 7.8}{\milli\electronvolt}$ (statistical) $\pm\,\SI{10}{\milli\electronvolt}$ (systematic, for an offset of up to \SI{\pm 5}{\kelvin}) and $\nu^* = \SI{2.6e12}{\per\second}$, uncertain by a factor of 1.6 (statistical, $1\sigma$) and 1.5 (systematic, same bound). A thermometer calibrated at the position of the crystal would remove the largest systematic, and a cryostat reaching below about \SI{80}{\kelvin}, where hopping adds less than \SI{10}{\kilo\hertz}, would give the static width $W_{b0}$ directly from the b line.

Because $E_a$ and $\nu^*$ are strongly correlated (0.91), raising or lowering both together gives nearly the same hop rate $k$; the fit therefore determines the rate much more precisely than $E_a$ and $\nu^*$ individually. The crossover temperature, at which the rate equals $k_c = \sqrt{M_2}/4$, follows directly from the fitted rate, interpolated between the cold and the hot data: $T_c = \SI{153 \pm 4}{\kelvin}$ (statistical) $\pm\,\SI{5}{\kelvin}$ (systematic). The statistical error is propagated from the fit covariance of $E_a$ and $\nu^*$; the systematic error is the change of $T_c$ when the fit is repeated with the cold temperatures shifted by \SI{\pm 5}{\kelvin}.

The frozen spectrum gives $\eta = \num{0.027(10)}$, whereas an ideal $C_{3v}$ center has $\eta = 0$ by symmetry. The deviation is not significant: $\eta = 0$ is excluded at $1.6\sigma$. It is not caused by a single line, and it persists when the ratio of the nuclear quadrupole moments, which we take from the literature, is fitted freely. Lines a--d were, however, recorded in separate scans over three hours, and a temperature drift of a few kelvin between them shifts the lines by amounts comparable to the deviation. A genuine $\eta$ would require a distortion common to all centers, but DFT finds the undistorted $C_{3v}$ structure to be a minimum. Strain from neighboring defects, in contrast, distorts each center differently and mainly broadens the lines. It can nevertheless mimic a small $\eta$, because any departure from axial symmetry shifts each line in the same direction, whatever the orientation of the distortion. Averaged over many centers, random strain therefore shifts the lines as a small common $\eta$ would; whether it explains the measured value requires a strain model of the crystal.

\subsection{Comparison with Theory and Outlook}

Without any fitted parameter, the CI-NEB barrier with harmonic transition-state theory gives $T_c = \SI{152}{\kelvin}$ and the MLFF MD gives \SI{155}{\kelvin}; the one-sided DFT uncertainty extends this range down to \SI{133}{\kelvin}. This agreement is notable. Semilocal and meta-GGA functionals systematically underestimate reaction barriers, and calculated defect formation and migration energies depend on the functional by amounts well beyond the few \si{\milli\electronvolt} that separate theory and experiment here~\cite{Cohen2008Insights, Mardirossian2017Thirty, Devi2022Effect}. In \ch{CaF2} itself, the calculated barrier of the fluorine-vacancy hop, \SIrange{0.29}{0.31}{\electronvolt}, is about half the \SIrange{0.5}{0.6}{\electronvolt} inferred from ionic conductivity~\cite{Ure1957Ionic_prim, Johnson1969Electrical_prim, Bollmann1972Concentration_prim, Levitskii1976Influence_prim, Oberschmidt1980Ionic_prim,Usiskin2021Ion}, although the conductivity value also contains defect formation and association. The reorientation studied here is a single, local jump observed directly, and therefore a clean test of calculated barriers. At the present precision, the attempt frequency does not discriminate between harmonic TST and MD, and the calculated $V_{zz}$ agrees with the measured value to within \SI{9}{\percent} ($1.3\sigma$).

The isomer shift offers a further test of the calculated electron densities. Its calculated value carries two calibration uncertainties: the change in nuclear charge radius between isomer and ground state, $\Delta\langle r^2\rangle$, known to about \SI{12}{\percent}, and the conversion of the calculated density at the nucleus into the density averaged over the finite nucleus, a single factor for all $s$-like contributions. Both are common factors and cancel in the ratio of the temperature coefficients of two centers computed with identical settings. In contrast to Mössbauer spectroscopy, where the second-order Doppler shift dominates the temperature dependence of the lines, it is negligible here (about \SI{1}{\hertz\per\kelvin}), so the measured coefficients are purely electronic. For the D center, the isomer shift has been measured between \SIlist{150;293}{\kelvin}~\cite{Higgins2025Temperature}; its ratio to the coefficient of the O center measured here between \SIlist{288;473}{\kelvin} is therefore a calibration-free test of the calculated densities, which we will address in a forthcoming publication.

This is the first observation of motional narrowing on a nuclear clock transition. Unlike NMR or Mössbauer spectroscopy, laser spectroscopy of \ch{^{229}Th} probes the dopant itself, selectively for each site and at a concentration of about \SI{100}{ppm}, and it measures the defect dynamics on the very transition a clock would use. From the line shape alone, hop rates from about $10^5$ to $10^{11}\,\si{\per\second}$ are accessible: the lower limit is where hopping first broadens the frozen lines, the upper where the narrowed line approaches the static width. The same analysis applies to charge-compensated \ch{^{229}Th} sites in other hosts. For clock development it means that any \ch{^{229}Th} site with a mobile compensator has a temperature-dependent line shape, which must be known before a site and an operating temperature are chosen.
% Specify following sections are appendices. Use \appendix* if there
% only one appendix.
%\appendix
%\section{}

% If you have acknowledgments, this puts in the proper section head.
\begin{acknowledgments}
We would like to thank Thomas Riebner and Johannes Tiedau for discussions on the frequency stabilization. We also thank Martin Pressler, Dieter Hainz, Monika Veit, Adrian Leitner, Markus Nemetz, and Johannes Sterba for their support in handling radioactive samples.\\
Part of this work has been funded by the European Research Council (ERC) under the European Union’s Horizon 2020 research and innovation programme (Grant Agreement No. 856415 and 101266822) and the Austrian Science Fund (FWF) [Grant DOI: 10.55776/F1004, 10.55776/PIN9526523, 10.55776/KIN4315625]. We acknowledge support from the \"Osterreichische Nationalstiftung für Forschung, Technologie und Entwicklung (AQUnet project). The project 23FUN03 HIOC [Grant DOI: 10.13039/100019599] has received funding from the European Partnership on Metrology, co-financed from the European Union’s Horizon Europe Research and Innovation Program and by the Participating States.

Part of this work is supported by the National Natural Science Foundation of China (Grant No. 92476001), the Chinese Academy of Sciences (CAS) Project for Young Scientists in Basic Research (Grant No. YSBR-085), the Anhui Initiative in Quantum Information Technologies (Grant No. AHY040200), the Shanghai Municipal Science and Technology Major Project (Grant No. 2019SHZDZX01), the Independent Deployment Project of Hefei National Laboratory (Grant No. ZB2025010100), the Quantum Science and Technology–National Science and Technology Major Project (Grant Nos. 2021ZD0300106, 2021ZD0302002, and 2021ZD0300902), the Strategic Priority Research Program of CAS (Grant Nos. XDA0520101 and XDB0920200), and the New Cornerstone Science Foundation.

\end{acknowledgments}

\section*{AI Use Disclosure}
Claude Code (Opus 5.5) assisted, under the authors' direction, with analysis code (line-shape and rate fits, stochastic Liouville spectra), DFT and MLFF workflows, figures, checks of derivations and numbers, and text revision. The authors verified all output and take full responsibility for the content.

% Create the reference section using BibTeX:
\bibliography{refs}

\end{document}